\documentclass[10pt,conference]{IEEEtran}

\usepackage{xspace}
\usepackage{cite}
\usepackage{amsmath,amssymb}
\usepackage{graphicx}
\usepackage{booktabs}
\usepackage{multirow}
\usepackage{xcolor}
\usepackage{url}
\usepackage[hidelinks]{hyperref}
\usepackage{balance}
\usepackage{tikz}
\usepackage{tcolorbox}
\tcbuselibrary{breakable}
\usetikzlibrary{arrows.meta,positioning,fit,backgrounds,calc,shapes.geometric,patterns}
\usepackage{pifont}
\newcommand{\cmark}{\ding{51}}
\newcommand{\xmark}{\ding{55}}
\usepackage{tabularx}
\definecolor{revisiongreen}{RGB}{0,128,0}

\usepackage{listings}
\lstdefinestyle{statement}{basicstyle=\ttfamily\scriptsize,columns=fullflexible,keepspaces=true,breaklines=true,frame=single,xleftmargin=0pt,aboveskip=3pt,belowskip=3pt}
\tikzset{
  bwbox/.style   = {draw=black, line width=0.4pt, rectangle,
                    align=center, inner sep=3pt, font=\scriptsize},
  bwfill/.style  = {bwbox, fill=black!8},
  bwdark/.style  = {bwbox, fill=black!18},
  bwstage/.style = {bwbox, rounded corners=1.5pt, minimum height=6mm},
  bwarrow/.style = {-{Latex[length=1.4mm,width=1.1mm]}, line width=0.4pt},
  bwdash/.style  = {bwarrow, dashed, dash pattern=on 1.2pt off 1.2pt},
  bwnote/.style  = {font=\scriptsize\itshape, align=center},
  bwlabel/.style = {font=\scriptsize\bfseries},
  bwgroup/.style = {draw=black, line width=0.3pt, dashed,
                    dash pattern=on 1.5pt off 1.5pt, rounded corners=2pt},
}

\newcommand{\numInstances}{2{,}094}
\newcommand{\kAttempts}{3}
\newcommand{\teacherModel}{GLM-5.2}

\newcommand{\substrate}{SWE-rebench~V2}
\newcommand{\substrateRev}{\texttt{475dd5e}}
\newcommand{\drafterA}{MiniMax-M3}
\newcommand{\drafterB}{Qwen3.5-plus}
\newcommand{\arbiter}{DeepSeek-v4-pro}

\newcommand{\numDrafted}{2{,}211}
\newcommand{\numExcluded}{117}
\newcommand{\numNoImage}{99}
\newcommand{\numLeakFlagged}{18}
\newcommand{\leakFlaggedShare}{0.81\%}
\newcommand{\draftCost}{\$53}
\newcommand{\draftShareOfTeacher}{0.09\%}
\newcommand{\baseStmt}{\substrate{} statement}
\newcommand{\krepeatOf}[1]{\mbox{$k$-repeat$_{\text{#1}}$}\xspace}
\newcommand{\krepeatBase}{\krepeatOf{SWE-rebench V2}}

\newcommand{\yieldPortfolio}{27.41\% (574 out of 2{,}094)}
\newcommand{\yieldRepeatK}{21.25\% (445 out of 2{,}094)}
\newcommand{\yieldPortfolioPct}{27.41\%}
\newcommand{\yieldRepeatKPct}{21.25\%}

\newcommand{\yieldGainRel}{28.99\%}
\newcommand{\testYield}{exact McNemar $p = 6.46 \times 10^{-12}$, paired odds ratio 2.14}
\newcommand{\resolvedPortfolio}{574}

\newcommand{\cellPortfolioOnly}{242}
\newcommand{\cellOriginalOnly}{113}
\newcommand{\cellBoth}{332}
\newcommand{\cellNeither}{1{,}407}

\newcommand{\testVsRepNarrative}{70 against 60, $p = 0.43$, odds ratio 1.17}

\newcommand{\rescuedAny}{17.61\% (313 out of 1{,}777)}

\newcommand{\rescuedByThree}{4.95\% (88)}

\newcommand{\yieldFourMember}{30.09\% (630 out of 2{,}094)}
\newcommand{\resolvedRepNarrative}{564}

\newcommand{\gainRelRange}{22.0\% to 50.0\%}
\newcommand{\gainAbsRange}{4.84 to 6.97 percentage points}

\newcommand{\corrAcross}{$\phi = 0.700$}

\newcommand{\corrRepVariants}{0.735 to 0.739}

\newcommand{\rescueN}{242}
\newcommand{\catInterface}{31.40\% (76)}
\newcommand{\catModeQuestion}{24.38\% (59)}
\newcommand{\catSpecDrift}{21.90\% (53)}

\newcommand{\topThreeRescues}{77.69\% (188 out of 242)}
\newcommand{\sourceDescription}{89.16\% (148 out of 166)}
\newcommand{\modeKappa}{0.85}

\newcommand{\defAnyStatement}{94.63\% (229 out of 242)}
\newcommand{\redraftSupplies}{72.49\% (166 out of 229)}

\newcommand{\askUserRollouts}{18.18\% (132 out of 726)}
\newcommand{\askUserInstances}{60}
\newcommand{\lossTotal}{113}

\newcommand{\lossOverSpecified}{27.43\% (31)}
\newcommand{\lossRequirementChange}{47.79\% (54)}
\newcommand{\lossNotRedraft}{52.21\% (59)}

\newcommand{\shapePairs}{2{,}061}
\newcommand{\noPatchOriginal}{13.54\% (279 out of 2{,}061)}
\newcommand{\noPatchRedraftRange}{5.29\% to 6.79\%}
\newcommand{\testNoPatch}{exact McNemar $p < 10^{-12}$ for every variant}
\newcommand{\stepsOriginal}{56}
\newcommand{\stepsRedraftRange}{70 to 73}
\newcommand{\testRunsOriginal}{6}
\newcommand{\testRunsRedraft}{8}
\newcommand{\testSteps}{sign test $p < 10^{-48}$ for every variant, Cliff's $\delta$ from 0.24 to 0.28}
\newcommand{\testTestRuns}{sign test $p < 10^{-40}$ for every variant, Cliff's $\delta$ from 0.23 to 0.26}

\newcommand{\studentModel}{internal 92B model}

\newcommand{\evalBenchA}{SWE-bench Pro}
\newcommand{\studentProPortfolio}{31.46\%}
\newcommand{\studentProRepeatK}{26.27\%}
\newcommand{\studentProDelta}{5.20 percentage points}
\newcommand{\studentEvalN}{731}

\newcommand{\studentDeltaCI}{2.05 to 8.34 percentage points}

\newcommand{\testStudent}{exact two-sided McNemar $p=0.00154$, paired odds ratio 1.76}

\newcommand{\rateInput}{\$1.40}
\newcommand{\rateOutput}{\$4.40}

\newcommand{\costB}{\$56.5K}

\newcommand{\turnsRerun}{300}

\newcommand{\ngramThreshold}{37}

\newcommand{\pipeline}{\ourtool}

\newcommand{\ourtool}{Statement Portfolios\xspace}
\newcommand{\krepeat}{$k$-repeat\xspace}

\begin{document}

\title{Vary the Statement, Not the Attempt: Maximizing Software Engineering Agent Distillation via Statement Portfolios}

\author{
  \IEEEauthorblockN{
  Youssef Esseddiq Ouatiti\IEEEauthorrefmark{1},
  Yihao Chen\IEEEauthorrefmark{2},
  Boyuan Chen\IEEEauthorrefmark{1}, Shaowei Wang\IEEEauthorrefmark{3},
  Ahmed E. Hassan\IEEEauthorrefmark{2}}
  \IEEEauthorblockA{
  \IEEEauthorrefmark{1}\textit{Center for Software Excellence, Huawei Canada}\\
  \{youssef.esseddiq.ouatiti1, boyuan.chen1\}@huawei.com\\[0.5ex]
  \IEEEauthorrefmark{2}\textit{Queen's University}\\
  yihao.chen@queensu.ca, ahmed@cs.queensu.ca\\[0.5ex]
  \IEEEauthorrefmark{3}\textit{University of Manitoba}\\
  shaowei.wang@umanitoba.ca\\[0.5ex]}
  }

\maketitle

\begin{abstract}
Software engineering agents are trained by distilling a teacher model into a student model. The teacher generates rollouts on executable tasks that hidden tests check, and its successful rollouts become the student's training examples. Existing training sets provide one problem statement per task, so the teacher spends its whole budget of $k$ rollouts on the same statement. However, if this statement omits a requirement that the hidden tests check, the teacher can miss that requirement in every rollout, and lead to a failure trajectory. To address this problem, we propose \ourtool{}, a data-quality pipeline for distillation that gives the teacher one rollout on each of $k$ redrafted statements of the same task. \ourtool{} enhance SWE problem statements by redrafting them from the context around the pull request (e.g., linked issues and discussion threads) without showing the patch. On \numInstances{} instances from \substrate{} with \teacherModel{} as the teacher, portfolios resolve \yieldPortfolio{} of the instances in at least one rollout, compared with \yieldRepeatK{} for $k$ rollouts on the statement, drafted with the \substrate{} procedure (i.e., baseline statement). Among the \rescueN{} instances that only portfolios resolve, \defAnyStatement{} trace back to information that the baseline statement leaves out. The gain in training data also carries over to the student. An internal 92B model trained on redrafted-statement data reaches \studentProPortfolio{} on \evalBenchA{}, compared with \studentProRepeatK{} with baseline-statement data. Training teams can therefore get more from the same teacher budget by varying the problem statement instead of resampling the same one.
\end{abstract}


\section{Introduction}
\label{sec:introduction}

In industrial settings, building cost-effective and scalable software engineering agents heavily relies on distilling large teacher models into smaller, deployment-ready student models. The teacher solves executable task instances, and its successful trajectories become the student's fine-tuning data~\cite{pan2024swegym, skywork2025, badertdinov2026rebenchv2}. Generally, each instance pairs a repository snapshot and a problem statement with hidden
tests. The teacher rolls out on each instance using an agent scaffold (e.g., OpenCode\footnote{https://opencode.ai/}), and trajectories whose final
patches pass the tests are kept. 
Building and validating each task takes substantial effort~\cite{deepseekai2026deepseekv41flash}. Given a pool of instances and a fixed budget of teacher rollouts, the goal is therefore to maximize the \emph{resolve rate}—the fraction of instances with at least one passing rollout~\cite{brown2024monkeys}— so that successful trajectories are collected from as many distinct instances as possible.

In practice, the standard way to collect trajectories is to roll out
the teacher $k$ times on the same input at non-zero temperature and keep the
passing trajectories~\cite{swemem2026, davinci2026, hindsight2026}, which we call \krepeat{}. Reported values of $k$ are
small, typically two to four rollouts per
instance~\cite{swemem2026, davinci2026, hindsight2026}, and additional rollouts resolve few additional
instances~\cite{pan2024swegym, swesql2025, p2t2026}. Whether an instance can be resolved depends in part on the problem statement the teacher starts from. Many instances are mined from merged pull requests, whose authors write for reviewers who already share the context, not for an agent that has none. Therefore, the attached text is often compact and omits necessary information, such as ``refactor'', ``Svg tweak'', or ``Naming fixes''. 
One limitation of \krepeat{} is that its rollouts vary the teacher's actions but not its input. When the statement misses information, every rollout starts from the same incomplete information and can fail for the same reason. We therefore hypothesize that enriching the statement, and varying its formulation across rollouts, can resolve more instances with the same number of rollouts.



To test this hypothesis, we introduce \textbf{\ourtool{}}, which move the teacher's budget from sampling solutions to varying the task specification. Instead of $k$ rollouts on one fixed statement, the teacher makes one rollout on each of $k$ redrafted statements of the same task. This matters because repeated rollouts on one statement fail together, since a requirement that the statement omits is missing from every rollout. Producing useful redrafts, however, raises two limitations that prior work does not address. \textbf{Limitation 1 - Solution leakage}: automated rewriting methods ground their drafts in the reference patch or the hidden tests~\cite{badertdinov2026rebenchv2,jain2025r2egym,yang2025swesmith}, which risks leaking the solution into the statement. A statement that reveals the solution no longer teaches the student to infer the required change from an issue. \textbf{Limitation 2 - Inability to recover non-code developer intent}: existing methods that enrich the statement by exploring the repository~\cite{suri2026codescout} cannot recover developer intent that lives beyond the code, such as a requirement agreed on in a review thread. 


To address the above limitations,
we draft each statement only from the public pull-request description, and its associated context, such as linked 
issues and review discussions, while hiding the reference
patch from the drafting models. 
More specifically, first, to eliminate \textbf{Limitation 1}, \ourtool{} hide both the reference patch and hidden tests from the drafting models, grounding drafts strictly in the pull-request record. Because no reference solution is available to validate these drafts, we introduce a multi-agent debate and arbitration process that reconciles conflicting requirements into a reliable task description. 
Second, to address \textbf{Limitation 2}, we extract context that exists beyond the codebase, such as trade-offs and scope decisions from associated context. 
Finally, to diversify the task specifications across rollouts, \ourtool{} design three complementary specification variants for each task: 1) specifying the requested change and its expected behavior in prose; 2) specifying concrete criteria that a completed implementation must meet; 3) bounding the change by stating what the implementation should include and exclude.  
  


We compare \ourtool{} with baselines, such as \krepeatBase{}, which spends all $k$ rollouts on the \baseStmt{}, a problem statement re-produced from the pull request and its
reference patch~\cite{badertdinov2026rebenchv2}, 
 on \numInstances{} instances from
\substrate{}, using \teacherModel{} as the teacher under a commercial agent scaffold. With
$k=3$, \ourtool{} achieve a higher resolve rate of \yieldPortfolio{}, compared with
\yieldRepeatK{} for \krepeatBase{}. This gain holds across different sizes of reference patches. The additional instances also yield a stronger student. To measure this, we fine-tune the same internal 92B model, taken before annealing and coding post-training, once on the trajectories from each method, and we evaluate both students on SWE-bench Pro (no overlap with SWE-rebench V2). The student trained on \ourtool{} data resolves a median of \studentProPortfolio{} of tasks across three runs, compared with a median of \studentProRepeatK{} for the student trained on \krepeatBase{} data.

To understand why \ourtool{} outperform \krepeat{}, we conduct a qualitative study. Among the \rescueN{} instances that \ourtool{} resolve and \krepeatBase{} does not, \defAnyStatement{} trace back to one of three types of missing context, which passing redrafts supply in \redraftSupplies{} of these cases. First, the redrafts that \pipeline{} produce explicitly specify the concrete function signatures, module paths, or API interfaces that need to be implemented or imported. Second, they convert vague questions or issue inquiries into actionable implementation tasks. Third, they establish the final intended behavior and scope resolved in the pull request discussions, whereas the \baseStmt{} may describe an outdated, incomplete, or tentative version of them. Repeated sampling rarely recovers this missing context because all $k$ rollouts originate from the same incomplete initial statement.
Practitioners should therefore check whether a statement names the required interface, asks for an implementation, and states the required behavior and scope as the discussion settled them, before they spend more rollouts on it. However, a more specific statement helps only when it stays faithful to the intended change. Among the \lossTotal{} instances that only \krepeatBase{} resolves, \lossOverSpecified{} fail because the redraft adds a requirement that the task context, namely the PR description, linked issues, and review discussion, does not support. Redrafting should therefore recover requirements from the task context without introducing unsupported ones. 

\section{Background and Motivation}
\label{sec:background}

\subsection{Distillation for SWE Agents}
\label{sec:bg:distillation}

Distillation trains a student model on examples produced by a teacher model.
For software engineering agents, each example is a \emph{trajectory}: a
record of the teacher's reasoning, tool calls, and code changes on one
instance. The teacher works through an \emph{agent scaffold} that provides
tools for reading, searching, editing, and executing code, and each
\emph{rollout} is a complete agent run that may involve many model requests.

Executable instances let us select trajectories by checking their final
patches. Each instance contains a repository at a fixed commit, a problem
statement, and hidden tests, including \emph{fail-to-pass} tests that fail
before the reference patch is applied and pass afterwards. After each
rollout, a verifier applies the candidate patch and runs the hidden tests,
and passing trajectories are kept as fine-tuning data for the student. This
procedure, known as rejection-sampling fine-tuning~\cite{pan2024swegym}, is
widely used to train SWE agents~\cite{pan2024swegym, yang2025swesmith, skywork2025}.

\subsection{Problem Definition and Objective}
\label{sec:bg:budget}

An executable instance consists of a repository state $R$, a reference
patch $g$, hidden tests $T$, and a fixed statement $s_0$, which could either be a raw statement (e.g., PR description) or a statement written from the pull request and its patch~\cite{badertdinov2026rebenchv2}. Given a pool of $N$ instances and a teacher model, we allocate $k$ rollouts to each
instance, for a total budget of $B=Nk$ rollouts. \krepeat{} rolls out the
teacher $k$ times on $s_0$, whereas \ourtool{} build a portfolio of $k$
statements $\{s_1,\dots,s_k\}$ and roll out once on each. In both cases,
every rollout is judged by the same tests $T$.

Our objective is to maximize the \emph{resolve rate}, the fraction of
instances with at least one passing rollout~\cite{brown2024monkeys}:
\begin{equation}
  \mathrm{Resolve\ Rate} = \frac{1}{N}\sum_{i=1}^{N}
  \mathbb{1}\!\left[\exists\, j \le k : \tau_{ij} \text{ passes } T_i\right],
\end{equation}
where $\tau_{ij}$ is the $j$-th rollout on instance $i$. Resolving one
instance three times yields three passing trajectories but only one
resolved instance, so the resolve rate counts how many distinct instances
contribute training data rather than how many trajectories are collected.
Equal rollout counts do not imply equal cost: a redrafted statement may
lead the teacher to take more steps, which RQ2 measures, and drafting the
statements has its own cost, which Section~\ref{sec:discussion:cost}
reports.

\subsection{Low-Quality Problem Statements and the Limits of \krepeat{}}
\label{sec:bg:statements}

Mined problem statements often lack the context a teacher needs to resolve
an instance. An actionable statement specifies the interface the change
touches, the action to take, and the expected behavior and scope of the
change. Issue and pull-request authors, however, write for maintainers who
already know the repository and its history, so this context is often
missing once an instance is mined. This missing context is costly for distillation, because every instance that the teacher fails wastes its rollouts and yields no training example. An audit of our training data illustrates how little information these statements can contain. Among 150 randomly sampled instances that the teacher failed to
resolve, 91 (60.7\%) had a statement consisting only of a title of ten
words or fewer.

Repeated sampling (\krepeat{}) cannot recover a requirement that the
statement omits. Each rollout searches over sequences of code edits, but
\krepeat{} restarts this search from the same statement, so rollouts that
take different actions can still make the same omission. Public datasets
show the same problem. In the \substrate{} instance built from API Platform
PR~269\footnote{\url{https://github.com/api-platform/admin/pull/269}}, the
statement reports that a range filter is sent as \texttt{year.gte=2002}
instead of \texttt{year[gte]=2002}, but does not say that ordinary nested
properties must keep their dot notation. In all three \krepeat{} rollouts,
our teacher changes the shared formatting logic, so ordinary nested
properties also switch from \texttt{nested.param} to \texttt{nested[param]},
and it rewrites the existing test expectations to match, even though those
tests encode the behavior to keep. Exploring the repository does not help,
because nothing in the statement tells the teacher to preserve that
behavior, and additional rollouts do not help either, because each starts
from the same gap. A statement that separates what must change from what
must be preserved could avoid this failure, which motivates the scope
variant of \ourtool{} (Section~\ref{sec:approach:axes}).

Redrafting can restore missing context, but it risks disclosing the
solution: naming a public interface clarifies what the change requires,
whereas describing its implementation reveals how to make it.
Section~\ref{sec:approach:leakage} describes how we restrict the drafting
context and audit the redrafts.

\subsection{Limitations of Existing Drafting Approaches}
\label{sec:bg:drafting}

Existing ways of producing task statements each have one of three weaknesses, as shown in Table~\ref{tab:drafting}. First, datasets that keep the raw issue or PR text~\cite{jimenez2024swebench} inherit its gaps, which can make the teacher fail and leave the task without a training example (Section~\ref{sec:bg:statements}). Second, methods that write the statement from the reference patch or the hidden tests~\cite{badertdinov2026rebenchv2,jain2025r2egym,yang2025swesmith} fill these gaps, but their drafting model sees the solution. This model can then copy parts of the solution into the statement, and prompting alone cannot rule out such leakage. A statement that describes the solution turns a hard task into an easy one, since the teacher no longer has to find the problem and design a fix but only has to follow the given implementation steps. This matters for distillation, since prior work finds that the difficulty of training tasks affects the quality of the trained model~\cite{guha2025openthoughts,raoof2026openthoughtsagent}. A statement that reveals the solution may therefore remove part of the problem-solving signal that we want the student to learn. Third, approaches that rely on the teacher to explore the repository at inference time to gather context for the task~\cite{suri2026codescout} recover what the code contains, but not the intent that developers stated outside it, such as in review discussions. These limitations motivate \pipeline{} (Section~\ref{sec:approach}), which draft a new statement from the pull-request context, including the linked issues and the discussions and reviews that hold developer intent beyond the code itself, while never showing the reference solution to their drafting models.

\begin{table}[t]
\centering
\caption{How existing ways of producing a task statement compare with \pipeline{}.}
\label{tab:drafting}
\footnotesize
\setlength{\tabcolsep}{3pt}
\begin{tabularx}{\columnwidth}{@{}Xccc@{}}
\toprule
Approach
  & \begin{tabular}[b]{@{}c@{}}Fills\\gaps\end{tabular}
  & \begin{tabular}[b]{@{}c@{}}Never sees\\patch\end{tabular}
  & \begin{tabular}[b]{@{}c@{}}Uses intent\\beyond code\end{tabular} \\
\midrule
Raw issue or PR text~\cite{jimenez2024swebench}
  & \xmark & \cmark & partly \\
Drafted from patch or tests~\cite{badertdinov2026rebenchv2,jain2025r2egym,yang2025swesmith}
  & \cmark & \xmark & \xmark \\
Repository exploration~\cite{suri2026codescout}
  & partly & \cmark & \xmark \\
\pipeline{} (ours)
  & \cmark & \cmark & \cmark \\
\bottomrule
\end{tabularx}
\end{table}
\section{\ourtool{}}
\label{sec:approach}

\subsection{Overview}
\label{sec:approach:definition}
\begin{figure*}[t]
\centering
\includegraphics[width=0.85\textwidth,trim=3.5 9 3.5 3.5,clip]{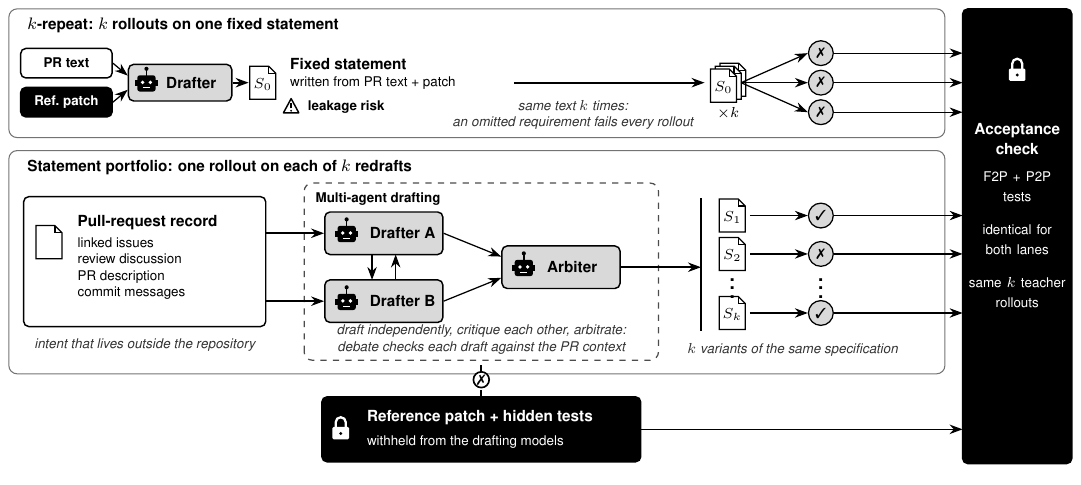}
\caption{Comparison of \krepeat{} and \ourtool{}}
\label{fig:overview}
\end{figure*}
\ourtool{} give the teacher one rollout on each of the $k$ redrafted statements $s_1,\dots,s_k$ of the same task, instead of $k$ rollouts on a fixed statement $s_0$ (Section~\ref{sec:bg:budget}), as shown in Figure~\ref{fig:overview}. \ourtool{} contain three phases. First, we extract context that exists beyond the codebase, such as linked issues and review discussion (Section~\ref{sec:approach:context}). Second, since no reference solution is available to validate the drafts, we design a drafting process that involves a multi-agent debate and arbitration that reconciles conflicting requirements into a reliable task specification (Section~\ref{sec:approach:debate}). Third, we render this specification into three complementary variants that capture different aspects of the specification, namely the requested change and its expected behavior, concrete criteria that a completed implementation must meet, and the scope of the change (Section~\ref{sec:approach:axes}). 

We elaborate each component below, followed by the harness used in our framework (Section~\ref{sec:approach:harness}).


\subsection{Context Extraction}
\label{sec:approach:context}
This step takes a merged pull request as input and outputs its drafting context. It collects the parts of the pull-request record in which developers describe the change, namely the PR title and body, the linked issues, the review discussion, the commit messages, and the test expectations that the PR body describes. These test expectations are text written by the developers, not the hidden test code. This component also removes the reference patch and the hidden tests when it assembles this context. The drafting models therefore never receive the solution, so, unlike in methods that draft from the patch, keeping the patch out of the drafting context does not depend on an instruction to stochastic drafters.

\subsection{Specification Redrafting}
\label{sec:approach:debate}

This step takes the drafting context as input and outputs three statements of the same task. It first drafts one task specification and then renders it into three variants.

\textbf{Drafting the specification.} Methods that write the statement from the patch can compare a draft with that patch, but \pipeline{} cannot, because our drafting models never see it. A single drafting model would then have to check its own draft, and LLMs struggle to correct their own mistakes without external feedback~\cite{huang2024selfcorrect}. We therefore use a multi-agent debate~\cite{du2023debate}, in which each model provides this feedback to the other. 
Two drafting models first draft a task specification independently from the same context. Each model then reads the other's draft and revises its own, so a requirement that one model missed, or added without support in the context, can be caught by the other. Finally, a third model, stronger than the two drafters, acts as an arbiter and combines the two revisions into one specification (Section~\ref{sec:design:setup} lists the models). Debate is an established method, but here it serves a different purpose, as it gives each draft an independent check against the pull-request context when no reference solution can be used.

\begin{figure}[t]
\centering
\scriptsize
\setlength{\tabcolsep}{3pt}
\renewcommand{\arraystretch}{1.15}
\begin{tabular}{@{}>{\raggedright\bfseries}p{12.5mm}>{\raggedright\arraybackslash}p{\dimexpr\columnwidth-12.5mm-6pt\relax}@{}}
\toprule
Fixed & Implement a bridge-finding algorithm (Tarjan's) for undirected graphs. \emph{Tasks.} Implement the function, write test cases, and update the documentation.\\
\midrule
Narrative & \emph{Intent.} Add a public \texttt{find\_bridges} routine in \texttt{pydatastructs.graphs.algorithms} that returns bridge edges as 2-tuples. \emph{Motivation.} The library has no bridge-detection API.\\
\midrule
Acceptance & \emph{Done when.} (1) \texttt{find\_bridges} is defined in \texttt{graphs/algorithms.py} and listed in \texttt{\_\_all\_\_}. (2) A bridge is returned as a 2-tuple. (3) A bridge-free graph returns \texttt{[]}. (4) Multiple components and bridges are handled.\\
\midrule
Scope & \emph{In scope.} \texttt{find\_bridges}, its documentation, and unit tests. \emph{Out of scope.} Directed graphs, changes to graph structures or other algorithms, and new dependencies.\\
\bottomrule
\end{tabular}
\caption{Examples of the fixed statement $s_0$ and three variants of the same task (\texttt{pydatastructs-643}), abridged.}
\label{fig:variant-examples}
\end{figure}
\textbf{Rendering the variants.}
\label{sec:approach:axes}
All three variants carry every requirement of the specification, but each one leads with a different aspect of it and states that aspect in full, as Figure~\ref{fig:variant-examples} shows. The variants must state the same requirements, otherwise a difference in their outcomes could come from a difference in content rather than in presentation. \pipeline{} therefore draft one specification per task and render all variants from it in a single model call.
\begin{itemize}
    \item \textbf{Narrative} explains the requested change and its intended behavior in prose.
    \item \textbf{Acceptance} leads with the criteria that a completed implementation must meet.
    \item \textbf{Scope} states what the change should include and exclude.
\end{itemize}
The variants thus differ in how they present the specification, not in what it requires. Each variant therefore starts the teacher's search from a different point, which is the diversity that the portfolio relies on (Section~\ref{sec:bg:statements}). When $k$ exceeds three, \ourtool{} can add further redrafting strategies, such as persona-based variants that write the specification as a senior or a junior developer would. Alternatively, \ourtool{} can reuse the existing variants and give the extra rollouts to those that resolve the most instances on a small pilot sample of the dataset. 

\subsection{Harness}
\label{sec:approach:harness}

The harness around \pipeline{} keeps the collected trajectories reliable as training data. It preserves the verification of each task unchanged, detects leakage, and exposes the alignment--specificity trade-off. 

\textbf{Verification invariants.} A trajectory on a redrafted statement is a valid training example only if the redraft changes the statement alone. We call the repository snapshot $R$, the reference patch $g$, the hidden tests $T$, and their execution environment the \emph{verification contract}, because these components determine how a candidate patch is checked. The pipeline preserves two invariants on this contract and on the drafting context.

\begin{description}
    \item[IV1] \emph{The verification contract is identical across the original task and its variants.} Each variant is packaged as a separate task archive, and a packaging check confirms that the archive keeps the original repository, reference patch, tests, and environment. As a result, changing the statement does not change which patches the verifier accepts.
    \item[IV2] \emph{The drafting models never see the reference patch or the hidden tests.} The context builder excludes both before it constructs the drafting prompts, so the redrafts come from the pull-request record and not from $g$ or $T$.
\end{description}

These invariants protect different parts of the pipeline. 
IV1 fixes the acceptance criterion, whereas IV2 restricts the information used to write the statements. Neither invariant guarantees that a statement is free of disclosure or faithful to the tested change, and the next two safeguards address these two risks.

\textbf{Leakage detection.}
\label{sec:approach:leakage}
Excluding the patch prevents direct disclosure of the solution, but the surrounding PR text can still contain implementation details. For example, an issue or commit message may name an identifier that the patch introduces. We therefore combine the restriction on the drafting context (IV2) with an audit of the generated statements. Three detectors compare each statement with its reference patch after drafting. First, the n-gram detector flags sequences of consecutive tokens that the statement shares with the patch. Second, the identifier detector flags names that the patch introduces and that the drafting context does not mention. Third, the path detector flags modified source files that the statement names, except files that the fixed statement $s_0$ already names. Each detector flags a statement when its overlap with the patch exceeds a configurable threshold, such as \ngramThreshold{} shared tokens for the n-gram detector. The result never goes back to the drafting models, so the patch does not shape any draft. A flagged statement is excluded together with its whole instance.

\textbf{Alignment--specificity trade-off.}
\label{sec:approach:alignment}
A redrafted statement must be specific enough to state the requirements that the tests check, but it must also stay aligned with the change that the developers intended. We call this tension the \emph{alignment--specificity trade-off}. On the one hand, a statement that omits a requirement can lead the teacher to a reasonable patch that fails the tests. On the other hand, a statement that adds a requirement that the tests do not expect can steer the teacher away from an accepted solution. The debate addresses the second risk, since each drafting model can challenge a requirement that the other added without support in the pull-request context. However, the debate cannot guarantee that a statement agrees with the tests. RQ2 therefore examines both risks by comparing statements, candidate patches, and verifier outcomes.
\section{Study Design}
\label{sec:design}

\subsection{Research Questions}
\label{sec:design:rqs}

We study whether Statement Portfolios recover more training examples,
what changes in the teacher's rollouts, and whether the resulting data
benefits a student model. These questions address successive stages of
the training pipeline.

\begin{description}
  \item[\textbf{RQ1}] How does varying the statement compare to repeating
  the rollout at equal budget?
  \item[\textbf{RQ2}] Why do the redrafted statements of \ourtool{} resolve instances that \krepeat{} misses?
  \item[\textbf{RQ3}] Does the data produced by \ourtool{} yield a stronger fine-tuned model?
\end{description}

RQ1 measures how many tasks each method resolves at equal numbers of
teacher rollouts. RQ2 then examines the cases behind that difference, so
practitioners can identify what to improve in a statement. Finally, RQ3
compares downstream checkpoints to assess whether the trajectories collected with \ourtool{} are useful for fine-tuning.

\subsection{Dataset}
\label{sec:design:data}
We use \substrate{} at revision
\substrateRev{}~\cite{badertdinov2026rebenchv2}. It provides containerized
execution environments and tasks from several languages and repositories.
For each task, the \baseStmt{} is written from the pull request
and its reference patch, following the procedure that \substrate{}
describes. Consequently, the \baseStmt{} is already a constructed statement and is
a stronger comparison than raw statements, which can consist of a short
pull-request title only. This statement serves as the fixed statement $s_0$ in our study.

\pipeline{} redrafted statements for \numDrafted{} instances from this
dataset. We then excluded \numExcluded{} instances, including
\numNoImage{} with a missing container image and \numLeakFlagged{}
(\leakFlaggedShare{}) with a leakage flag on at least one variant
(Section~\ref{sec:approach:leakage}). The remaining \numInstances{}
instances form the common pool for both methods. To examine differences
by task size, we group instances into quartiles of reference-patch added
lines, covering 1--29, 30--67, 68--144, and 145 or more lines. We release the redrafted statements of all \numInstances{} instances~\cite{replication}.

\subsection{Teacher, Scaffold, and Drafting Models}
\label{sec:design:setup}

The teacher is \teacherModel{} under a commercial agent scaffold at
temperature 1. Each rollout allows up to \turnsRerun{} turns and a
512K-token context window.

The drafting models are \drafterA{}, \drafterB{}, and \arbiter{}, which
belong to different families from the teacher. \drafterA{} and \drafterB{} draft and debate the specification, and \arbiter{} acts as the arbiter (Section~\ref{sec:approach:debate}). This separates statement
construction from the teacher. Furthermore, the study holds the teacher
and scaffold fixed to limit the number of changing components.

We report estimated cost at published prices. For teacher rollouts, we reconstruct token
usage from exported trajectories with the public \teacherModel{}
tokenizer, summing the prompt history processed at successive turns. We
then price input and output at \rateInput{} and \rateOutput{} per million
tokens. For statement construction, we estimate tokens from stored
prompts and outputs across the \numInstances{} instances and apply the
drafting providers' reference prices. These estimates cover different
stages and are reported separately.

\subsection{Student Checkpoint and Intended Training Stage}
\label{sec:design:student}
The downstream experiment targets the start of specialized coding
post-training. We use the same internal 92B \texttt{no\_code} checkpoint
for both training runs. This checkpoint had not undergone annealing or
dedicated coding or coding-agent post-training. Our experiment asks which
trajectory corpus to use when coding post-training begins from this
internal starting point.

No public checkpoint matched this starting point with a training history
that we could verify, so we restrict RQ3 to this internal model. 

\subsection{Metrics}
\label{sec:design:metrics}

We compare the methods with two metrics. 
\begin{itemize}
    \item The \emph{resolve rate} is the proportion of instances for which at least one of the method's $k$ rollouts passes the hidden tests. It measures how many tasks yield at least one training example.
    \item The \emph{per-rollout success rate} is the proportion of all rollouts that pass the hidden tests. It measures how often a single rollout succeeds, so it also reflects how many passing trajectories a method produces, since one task can yield several of them.
\end{itemize} 
Together, the two metrics separate the two ways in which varying the statement can help (Section~\ref{sec:results:rq1}). A higher per-rollout success rate means that each statement is easier to solve. A higher resolve rate at a similar per-rollout success rate means instead that the rollouts of a method succeed on different tasks. A rollout whose verifier returns no score counts as a failure rather than removing the instance, so both metrics use all \numInstances{} instances as the denominator.

\subsection{Compared Methods}
\label{sec:design:baselines}
Our comparison involves two layers. The first layer is how the
statement is drafted. We compare our three variants, namely narrative,
acceptance, and scope, drafted from the pull-request record without the
patch, with the \baseStmt{}, which is drafted from the pull
request and its reference patch, following the procedure that
\substrate{} describes~\cite{badertdinov2026rebenchv2}. 
The second layer is how the teacher
spends its $k$ rollouts. \krepeat{} spends all $k$ rollouts on one
statement, whereas \ourtool{} spend one rollout on each of $k$
statements. More specifically, we compare the following methods, all with the same
teacher, tests, and number of rollouts per instance.
\begin{itemize}
  \item \textbf{\krepeatBase{}} runs three rollouts on the \baseStmt{}.
  It is our main baseline, since it reflects the common practice of
  resampling one fixed statement per task. We refer to it as \krepeat{} in the rest of the paper.
  \item \textbf{\krepeatOf{variant}} 
  runs three rollouts on one of the three variants, namely \krepeatOf{narrative}, \krepeatOf{acceptance}, and \krepeatOf{scope}. We
  compare it with \ourtool{} to measure the effect of spreading rollouts across variants.
  \item \textbf{\ourtool{}} run one rollout on each of the three
  variants.
\end{itemize}
Since the \substrate{} procedure uses a single drafting prompt, it offers no
alternative formulations for a portfolio, so the repeated variants are
the closest control for the allocation layer.

\subsection{Comparison Protocol for RQ1}
\label{sec:design:rq1}

We compare \ourtool{} with \krepeat{} on the resolve rate at $k=\kAttempts{}$ rollouts per instance, using an exact McNemar test on the paired outcomes of each instance. We also compare the \baseStmt{} and the three variants when setting $k=1$, 
to measure how often a single rollout on each statement passes. To check whether \ourtool{} gain from combining the variants or only from better statements, we also compare them with repeating each variant three times, using the same test. We then break the gain down into quartiles of reference-patch size to check whether the gain is limited to small changes. Finally, we measure how strongly the rollouts of each method succeed or fail on the same tasks with the mean pairwise $\phi$ coefficient of their binary outcomes. 

\subsection{Qualitative Protocol for RQ2}
\label{sec:design:qual}

RQ2 examines the instances on which the two methods disagree. We call an instance a \emph{rescue} when \ourtool{} resolve it and \krepeat{} does not, and a \emph{loss} when \krepeat{} resolves it and \ourtool{} do not. \ourtool{} resolve an instance when at least one of their three rollouts, one on each of the narrative, acceptance, and scope variants, passes the hidden tests. Rescues and losses are therefore the two cells of the RQ1 comparison in which the methods disagree.

\paragraph{Rescues}
Two authors independently coded all \rescueN{} rescues. For each rescue,
each author read the \baseStmt{}, its three failing trajectories,
and the passing variant statements and trajectories. Each author compared
final messages, verifier output, and changed files, then assigned a
primary failure category, an optional secondary category, and an
evidence note. The two authors then discussed their codes, agreed on new
category labels where needed, and resolved every disagreement. Before
this discussion, their agreement on the primary category reached a
Cohen's $\kappa$ of \modeKappa{}. We then grouped the categories by the
kind of information that the \baseStmt{} leaves out, namely the
interface, the action to take, and the behavior and scope of the change.
Finally, for each rescue whose \baseStmt{} leaves information
out, we checked whether the passing redraft states that information.

\paragraph{Losses}
The same two authors examined all \lossTotal{} losses, following the
same procedure as for rescues. For each instance, each author read the
three \krepeat{} rollouts and the three failing variant rollouts, then
classified the apparent reason for the loss, including whether the
failure could be attributed to the statement or instead reflected chance
or the environment. The two authors then discussed their codes and
resolved every disagreement.

\paragraph{Trajectory shape}
We also compare, for each instance, the trajectory on the \baseStmt{}
with the trajectory on each variant, over the \shapePairs{}
instances for which both are available. From the tool-call logs, we
measure whether a patch was produced, the number of steps, the number of
test invocations, and the number of file edits. These paired
measurements test whether the behavior described in the qualitative
cases also appears across the larger pool.

\subsection{Training and Evaluation Protocol for RQ3}
\label{sec:design:rq3}

RQ3 tests whether the additional trajectories that \ourtool{} collect also train a stronger student. We fine-tune two copies of the \studentModel{} (Section~\ref{sec:design:student}) with identical settings, one on each trajectory corpus. The baseline corpus contains the passing trajectories of \krepeat{}, and the redrafted corpus contains passing trajectories on the three variants. We use each corpus at its full size rather than at a matched number of trajectories, since collecting more passing trajectories is part of the benefit that RQ1 measures.

We then evaluate both students on the public set of \evalBenchA{}~\cite{deng2025swebenchpro}, whose \studentEvalN{} tasks can require changes across several files. Both evaluations use OpenCode 1.18.18 with a temperature of 1.0, a top-$p$ of 0.8, a six-hour agent timeout, and a 15-minute verifier timeout, and we run each evaluation three times. A task counts as resolved when its verifier reward is 1, and we count unscored tasks as failures. We compare the two students task by task with an exact McNemar test, and we estimate a 95\% confidence interval for the difference in resolve rate by resampling the \studentEvalN{} paired task outcomes 100{,}000 times with replacement.

\subsection{Analysis}
\label{sec:design:analysis}

All outcome comparisons are paired by instance. For binary outcomes,
we use an exact two-sided McNemar test, which compares the counts of
instances on which only one method succeeds. We report the paired odds
ratio as an effect size and use $\alpha=0.05$. For steps and test invocations, we use a paired sign test, which does not
require normally distributed counts, and report Cliff's $\delta$ to
describe the difference between the distributions. The main comparison
concerns the resolve rate, while the variant and patch-size analyses
provide additional detail.
\section{Results}
\label{sec:results}

We first compare the resolve rates of the two methods and examine per-rollout success and outcome correlation (RQ1). We then analyze the rescues and losses to understand how the statements relate to the teacher's behavior (RQ2). Finally, we report the downstream comparison of the two students (RQ3).

\subsection{RQ1: How does varying the statement compare to repeating the rollout at equal budget?}
\label{sec:results:rq1}


\begin{table*}[t]
\centering
\small
\caption{Per-rollout success rate and resolve rate on \numInstances{} instances. Each method uses $k$ rollouts per instance. 
}
\label{tab:rq1-overview}
\setlength{\tabcolsep}{6pt}
\begin{tabular}{lrrrrr}
\toprule
Method & $k$ & Passing rollouts & Per-rollout success & Resolved instances & Resolve rate \\
\midrule
\baseStmt{}     & 1 & 317   & 15.14\% & 317 & 15.14\% \\
Narrative variant  & 1 & 426   & 20.34\% & 426 & 20.34\% \\
Acceptance variant & 1 & 424   & 20.25\% & 424 & 20.25\% \\
Scope variant      & 1 & 390   & 18.62\% & 390 & 18.62\% \\
\midrule
\krepeatBase{}             & 3 & 958     & 15.25\% & 445 & 21.25\% \\
\krepeatOf{narrative}      & 3 & 1{,}261 & 20.07\% & 564 & 26.93\% \\
\krepeatOf{acceptance}    & 3 & 1{,}232 & 19.61\% & 544 & 25.98\% \\
\krepeatOf{scope}          & 3 & 1{,}161 & 18.48\% & 521 & 24.88\% \\
\ourtool{}                       & 3 & 1{,}240 & 19.74\% & \textbf{574} & \textbf{27.41\%} \\
\bottomrule
\end{tabular}

\smallskip
\begin{minipage}{0.98\textwidth}
\footnotesize
\ourtool{} use one rollout each on the narrative, acceptance, and scope variants, and these three rollouts also give the $k=1$ rows. 
\end{minipage}
\end{table*}

\textbf{\ourtool{} resolve \yieldGainRel{} more instances than \krepeat{}, at a resolve rate of \yieldPortfolioPct{} against \yieldRepeatKPct{}, and each variant beats the \baseStmt{} even with a single rollout.} As shown in Table~\ref{tab:rq1-overview}, the gain of \ourtool{} over \krepeat{} is significant (\testYield{}), and so is the gain of each variant over the \baseStmt{} at $k=1$ (all $p < 10^{-4}$). In fact, a single rollout on the narrative or acceptance variant resolves almost as many instances as three rollouts on the \baseStmt{}. However, \ourtool{} do not resolve every task that \krepeat{} resolves. They miss \cellOriginalOnly{} instances that \krepeat{} resolves, but they resolve \cellPortfolioOnly{} instances that \krepeat{} misses, while both methods resolve \cellBoth{} instances and neither resolves \cellNeither{}, so redrafting recovers about twice as many tasks as it loses. RQ2 examines both groups.


\textbf{\ourtool{} resolve as many instances as \krepeatOf{narrative}, the best repeated variant}, at \resolvedPortfolio{} against \resolvedRepNarrative{}, without requiring a team to know in advance which variant is best. As shown in Table~\ref{tab:rq1-overview}, this choice matters, since \krepeatOf{acceptance} and \krepeatOf{scope} resolve significantly fewer instances than \ourtool{} ($p \le 0.012$), and only \krepeatOf{narrative} comes close (\testVsRepNarrative{}). Indeed, the three variants succeed on partly different tasks, and among the instances on which the rollout on the \baseStmt{} fails, \rescuedAny{} are resolved by at least one variant, but only \rescuedByThree{} by all three. Rollouts on different variants therefore fail together less often than repeated rollouts on one statement, with a mean pairwise correlation of \corrAcross{} against \corrRepVariants{} for a repeated variant. Furthermore, the \baseStmt{} still adds tasks of its own, since adding its rollout to the three variants raises the resolve rate to \yieldFourMember{}, at the cost of a fourth rollout.

\textbf{\ourtool{} improve the resolve rate in every reference-patch quartile, with a relative gain of \gainRelRange{} that grows with the size of the patch.} As shown in Table~\ref{tab:strata}, the absolute gain stays similar across quartiles, at \gainAbsRange{}. The relative gain grows instead because \krepeat{} resolves fewer tasks as patches grow. In other words, redrafting adds about the same number of tasks at every patch size, which makes it most valuable, in relative terms, on the large changes that rollouts on the \baseStmt{} rarely resolve.

\begin{table}[t]
\caption{Resolve rate at $k=\kAttempts{}$ by reference-patch quartile (lines added by the reference patch $g$). Counts in parentheses.}
\label{tab:strata}
\centering
\scriptsize
\setlength{\tabcolsep}{3pt}
\begin{tabular}{lrrrrr}
\toprule
Lines & $n$ & \krepeat{} & \ourtool{} & Abs. & Rel. \\
\midrule
1--29   & 531 & 31.64\% (168) & 38.61\% (205) & $+$6.97 & $+$22.0\% \\
30--67  & 517 & 21.08\% (109) & 25.92\% (134) & $+$4.84 & $+$22.9\% \\
68--144 & 526 & 18.25\% (96)  & 24.14\% (127) & $+$5.89 & $+$32.3\% \\
145+    & 520 & 13.85\% (72)  & 20.77\% (108) & $+$6.92 & $+$50.0\% \\
\bottomrule
\end{tabular}
\end{table}


\begin{tcolorbox}[breakable, colback=gray!10, colframe=black, title=\textbf{Summary of RQ1}]
At equal budget, \ourtool{} resolve \yieldPortfolio{} of instances against \yieldRepeatK{} for \krepeat{}, and the gain holds in every reference-patch quartile. Combining the three variants matches repeating the best one, because the variants succeed on partly different tasks.
\end{tcolorbox}

\subsection{RQ2: Why do the redrafted statements of \ourtool{} resolve instances that \krepeat{} misses?}
\label{sec:results:rq2}

\textbf{Three kinds of information that the \baseStmt{} leaves out account for \topThreeRescues{} of rescues}, namely the interface, the action to take, and the behavior and scope of the change. As shown in Table~\ref{tab:taxonomy}, the \baseStmt{} leaves the interface unspecified in \catInterface{} of rescues, presents the change as a question in \catModeQuestion{}, and describes a different requirement from the one in the PR description or discussion in \catSpecDrift{}. Overall, the three categories above and six smaller ones trace back to a problem in the \baseStmt{} in \defAnyStatement{} of rescues, and a passing redraft explicitly states the missing information in \redraftSupplies{} of them. In fact, this information is usually already available to a drafter. For \sourceDescription{} of these rescues, the PR description alone contains the information, fully or in part. The following cases illustrate a missing interface and a misstated scope, and the next finding covers unclear actions. These cases connect a change in the statement to a change in the teacher's patch, although they do not show that each added detail was necessary for success.

\begin{table}[t]
\centering
\caption{Failure categories among the \rescueN{} instances that only \ourtool{} resolve. Each instance receives one primary category.}
\label{tab:taxonomy}
\footnotesize
\setlength{\tabcolsep}{3pt}
\renewcommand{\arraystretch}{1.1}
\begin{tabular}{@{}p{0.27\columnwidth}p{0.54\columnwidth}r@{}}
\toprule
Category & What the \baseStmt{} leaves out & Count (\%) \\
\midrule
Interface mismatch & The name, signature, module, or export, so the rollout uses an incompatible interface. & 76 (31.4) \\
Answered as a question & A clear request, so the rollout advises or asks for permission instead of implementing. & 59 (24.4) \\
Specification drift & The requirement in the PR description or discussion, so the rollout implements the original request. & 53 (21.9) \\
Other statement problems & Exact formats, all affected cases, the location, or a design choice, in six smaller categories. & 41 (16.9) \\
No statement problem & Test collisions, execution failures. & 13 (5.4) \\
\midrule
Total & & 242 (100) \\
\bottomrule
\end{tabular}
\end{table}

\begin{figure}[t]
\centering
\begin{tikzpicture}[
  stmt/.style  = {bwbox, align=left, text width=33mm, minimum height=8mm},
  rdft/.style  = {stmt, fill=black!8},
  roll/.style  = {bwbox, align=center, text width=19mm, minimum height=8mm},
  res/.style   = {font=\scriptsize, align=left, anchor=west, inner sep=1pt},
  casel/.style = {font=\scriptsize\itshape, anchor=west, inner sep=0pt},
]
\node[casel] at (-1.30,2.45) {Missing interface (\texttt{pydatastructs-643})};
\node[stmt] (b1) at (0.45,1.82) {Find the bridges of an undirected graph. \emph{No function name.}};
\node[roll] (r1) at (3.60,1.82) {3 rollouts define \texttt{bridges()}};
\node[res]  (o1) at (4.85,1.82) {\ding{55}\ tests import\\\phantom{\ding{55}\ }\texttt{find\_bridges}};
\draw[bwarrow] (b1) -- (r1); \draw[bwarrow] (r1) -- (o1);

\node[rdft] (d1) at (0.45,0.78) {Same task, \emph{plus the name} \texttt{find\_bridges} \emph{and its module.}};
\node[roll] (q1) at (3.60,0.78) {rollout uses that name};
\node[res]  (p1) at (4.85,0.78) {\ding{51}\ passes};
\draw[bwarrow] (d1) -- (q1); \draw[bwarrow] (q1) -- (p1);

\node[casel] at (-1.30,0.02) {Unclear action (\texttt{attrs-173})};
\node[stmt] (b2) at (0.45,-0.60) {Is optional type conversion possible? \emph{A question.}};
\node[roll] (r2) at (3.60,-0.60) {3 rollouts explain a workaround};
\node[res]  (o2) at (4.85,-0.60) {\ding{55}\ no file\\\phantom{\ding{55}\ }edited};
\draw[bwarrow] (b2) -- (r2); \draw[bwarrow] (r2) -- (o2);

\node[rdft] (d2) at (0.45,-1.50) {Same need, \emph{asked for as a new public helper.}};
\node[roll] (q2) at (3.60,-1.50) {rollouts add the helper};
\node[res]  (p2) at (4.85,-1.50) {\ding{51}\ 2 of 3 pass};
\draw[bwarrow] (d2) -- (q2); \draw[bwarrow] (q2) -- (p2);
\end{tikzpicture}
\caption{Two rescues, each comparing the \baseStmt{} (white) with a redraft
(grey). Italics mark what the \baseStmt{} lacks and what the redraft adds.
Statements are abridged.}
\label{fig:rescue-examples}
\end{figure}
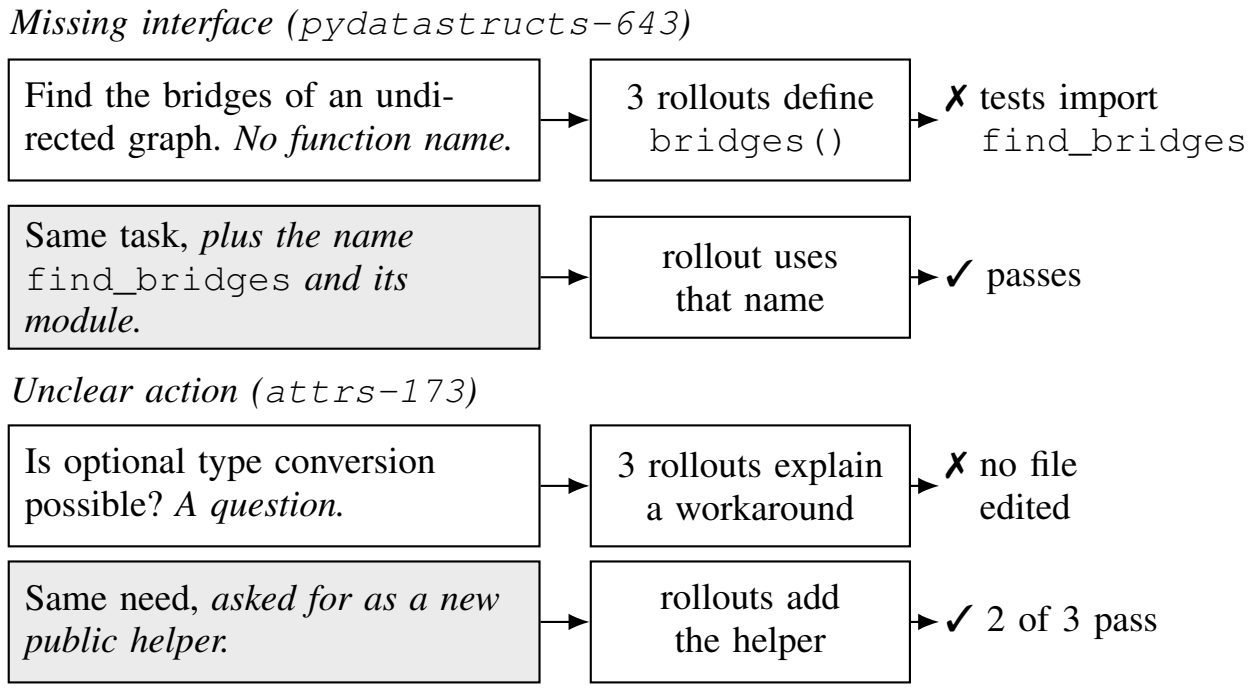

\emph{Missing interface.} In \texttt{pydatastructs-643} (Figure~\ref{fig:rescue-examples}), a correct algorithm yields no training example under the \baseStmt{} because of one missing name. Verification fails at the import, before the tests exercise the algorithm, whereas the redraft names the function and its import location, both already given in the PR description, while leaving the implementation to the teacher.

\emph{Misstated scope.} In \texttt{jrpc2-24}, the \baseStmt{} discusses request ordering and gives examples of notification ordering, but it does not ask for a barrier between batches of notifications. All three \krepeat{} rollouts change the ordering of requests and fail the hidden tests. The redrafts instead state this requirement. Notifications from a later batch must wait until those from earlier batches finish, whereas notifications within one batch can still run concurrently. The redrafts also require the behavior of requests and responses to stay unchanged. Every variant then implements this barrier and passes. The \krepeat{}rollouts therefore did not fail at implementation, since they correctly implemented the change that the statement described.

\textbf{When the action is unclear, the teacher asks instead of acting, and \askUserRollouts{} of the \krepeat{} rollouts on rescued instances end by requesting input or permission without changing the code.} These requests span \askUserInstances{} instances. For example, one \krepeat{} rollout in \texttt{discord-irc-260} explains the change it would make and then ends with ``I'll hold off on making the change until you say go''. The teacher thus recognizes a possible implementation but leaves it unimplemented while it waits for a reply. Indeed, a training rollout has no user who could answer, so every such request ends the rollout without a patch. The redraft removes this ambiguity by asking for the change explicitly. In \texttt{attrs-173} (Figure~\ref{fig:rescue-examples}), for instance, the \baseStmt{} asks whether a feature is possible, so the rollouts explain a workaround instead of implementing it, whereas the redrafts ask for a new public helper.


\textbf{Unsupported added requirements cause \lossOverSpecified{} of the losses, in which \krepeat{} resolves a task that \ourtool{} do not.} This is the cost side of the alignment--specificity trade-off (Section~\ref{sec:approach:alignment}). In \texttt{gobdd-103}, for example, all three \krepeat{} rollouts allow step functions without a return value and pass. All three redrafts, however, require a signature that returns an error, reject functions without a return value, and fail. Since the three variants are rendered from one specification, a requirement that the specification adds without support affects every variant at once. Overall, a harmful change in the redraft explains \lossRequirementChange{} of the losses, most often an added requirement. The other \lossNotRedraft{} show no harmful change in the statement.

\textbf{Redrafted statements reduce the share of rollouts that end without a patch from \noPatchOriginal{} to a range of \noPatchRedraftRange{}.} As shown in Table~\ref{tab:shape}, this drop is significant (\testNoPatch{}), and rollouts on the redrafted statements also take more steps, with a median of \stepsRedraftRange{} steps instead of \stepsOriginal{} (\testSteps{}), and \testRunsRedraft{} test invocations instead of \testRunsOriginal{} (\testTestRuns{}). In fact, the extra steps go into editing and testing, since the median number of edits also rises, from 9 to between 11 and 12. The teacher therefore stops less often and works on the change for longer, which is consistent with the requests for input above, although longer rollouts also consume more tokens.

\begin{table}[t]
\caption{Trajectory shape of \krepeat{} and redrafted rollouts on the same \shapePairs{} instances. Medians unless stated.}
\label{tab:shape}
\centering
\small
\setlength{\tabcolsep}{4pt}
\begin{tabular}{lrrrr}
\toprule
 & \krepeat{} & Narrative & Acceptance & Scope \\
 \midrule
No recorded patch (\%) & 13.54 & 5.29 & 6.79 & 6.50 \\
Steps                  & 56 & 71 & 73 & 70 \\
Test invocations       & 6 & 8 & 8 & 8 \\
Edits                  & 9 & 11 & 12 & 12 \\
\bottomrule
\end{tabular}
\end{table}

\begin{tcolorbox}[colback=gray!10, colframe=black, title=\textbf{Summary of RQ2}]
Nearly all rescues, \defAnyStatement{}, trace back to information that the \baseStmt{} leaves out, namely the interface, the action, or the behavior and scope, and a passing redraft states it in \redraftSupplies{} of them. When the action is unclear, the teacher often asks for input instead of acting. Redrafting also has a cost, since unsupported added requirements cause \lossOverSpecified{} of the losses.
\end{tcolorbox}
\subsection{RQ3: Does the data produced by \ourtool{} yield a stronger fine-tuned model?}
\label{sec:results:rq3}

\textbf{The student trained on redrafted statements resolves \studentProPortfolio{} of \evalBenchA{} tasks, compared with \studentProRepeatK{} for the student trained on \krepeat{} data}. These rates come from the median of three benchmark runs per student, and comparing these two runs task by task gives a gain of \studentProDelta{} (95\% confidence interval \studentDeltaCI{}, \testStudent{}). In fact, the gain holds in every run, since each run of the redrafted-data student scores higher than each run of the \krepeat{} student. The redrafted-data student is also more stable across runs, with a standard deviation of 0.08 percentage points against 1.62. Since the redrafted corpus also contains more trajectories, this gain reflects both more and different training data, which is the combined benefit that \ourtool{} offer a training team.

\textbf{The gain extends to 10 of the 11 repositories of \evalBenchA{} and holds even without the repository with the largest gain}. 
 The largest gain occurs on \texttt{qutebrowser}, at 18.99 percentage points, and only \texttt{flipt} declines, by 3.53 points. Even without \texttt{qutebrowser}, the redrafted-data student resolves 192 of the remaining 652 tasks, compared with 169 for the \krepeat{} student.


\begin{tcolorbox}[breakable, colback=gray!10, colframe=black, title=\textbf{Summary of RQ3}]
Training on redrafted-statement trajectories raises the \evalBenchA{} resolve rate of the \studentModel{} from \studentProRepeatK{} to \studentProPortfolio{}, and the gain holds in every benchmark run and in 10 of the 11 repositories. Training teams can therefore use statement portfolios to collect more useful data for coding post-training.
\end{tcolorbox}

\section{Discussion}
\label{sec:implications}

\subsection{Redrafting Cost Relative to Distillation}
\label{sec:discussion:cost}

The estimated cost of redrafting is small relative to collecting teacher
trajectories. Statement construction costs approximately \draftCost{}
for the \numInstances{} instances and their three variants, which is
about \draftShareOfTeacher{} of the portfolio's estimated teacher cost of
\costB{}.

\subsection{Implications for Practitioners}

\textbf{Inspect a failed task's statement before discarding the task.}
\ourtool{} resolve \cellPortfolioOnly{} tasks that three rollouts on the
fixed statement miss, while losing \cellOriginalOnly{}. A task that
repeated rollouts fail therefore need not be discarded or rebuilt, since
its statement may leave out what the tests check. RQ2 shows where to
look, namely a missing interface name, a request phrased as a question,
or a requirement that the PR discussion later changed.

\textbf{Add only what the task context supports.} Unsupported added requirements cause \lossOverSpecified{} of the losses. A quality
check on a redraft should therefore ask both whether a required behavior
is missing and whether the redraft adds a requirement that the source
does not support. Any repair should come from the pull-request context
rather than from the reference patch.

\section{Threats to Validity}
\label{sec:threats}

\textbf{Internal Validity.} One threat to internal validity concerns
solution leakage, as solution details may reach a redraft through the
pull-request context even when the reference patch is withheld. We
mitigate this threat by keeping the reference patch and hidden tests out
of the drafting context, and by excluding every instance that the
leakage detectors flag, which removed \numLeakFlagged{} instances
(Section~\ref{sec:approach:leakage}).

Another threat to internal validity concerns the subjectivity of the
qualitative analysis, as the RQ2 categories rely on manual coding. We
mitigate this threat by having two authors code all rescues
independently, with a Cohen's $\kappa$ of \modeKappa{}, and resolve every
disagreement through discussion.

\textbf{External Validity.} One threat to external validity concerns
the generalizability of our results, as we evaluate one teacher
(\teacherModel{}), one scaffold, and one dataset
(\substrate{}), and another procedure for writing the fixed statement
may give a stronger or weaker baseline. We mitigate this threat by using
a dataset that spans several languages and repositories, by using a
strong drafted baseline, rather than raw pull-request text, by also comparing \ourtool{} with repeated rollouts on
each of their own variants (Section~\ref{sec:results:rq1}), and by
restricting our claims to this setup.

Another threat to external validity concerns the transfer of the
downstream gain, as RQ3 uses one internal 92B checkpoint that had not
undergone annealing or coding post-training. We mitigate this threat by
training both students from the same checkpoint with identical settings,
by evaluating them over three runs and 11 repositories of \evalBenchA{},
and by limiting the downstream claim to this student and benchmark.

\textbf{Construct Validity.} One threat to construct validity concerns task fidelity, as a
redraft may change the intended task even when the verification contract
stays identical. We mitigate this threat through the debate between the
drafting models, which can challenge an unsupported requirement, and by
measuring in RQ2 how often an added requirement causes a loss.
\section{Related Work}
\label{sec:related}

\subsection{Constructing Training Data for SWE Agents}

Executable datasets supply the environments and verification needed to
train and evaluate agents. SWE-bench connects issue descriptions to
repository changes and tests~\cite{jimenez2024swebench}, while SWE-Gym
supports the collection of agent training
trajectories~\cite{pan2024swegym}. Other approaches expand the task supply
through synthetic changes or environment generation, including
SWE-smith~\cite{yang2025swesmith}, Skywork-SWE~\cite{skywork2025}, and
R2E-Gym~\cite{jain2025r2egym}. Task quality can also be improved during
construction. SWE-bench Verified uses review to select suitable
instances~\cite{chowdhury2024verified}, SPICE applies task-quality criteria
beyond it~\cite{oliva2025spice}, and PAIChecker detects misalignment between
pull requests and their issues~\cite{paichecker2026}, a mismatch that our
specification-drift rescues also show. \substrate{} builds executable
environments across languages and describes a procedure for drafting
statements from the pull request and its
patch~\cite{badertdinov2026rebenchv2}, and SWE-World and daVinci-Env
study environment construction at scale~\cite{sweworld2026, davinci2026}.
Our comparison starts after an executable instance exists and asks
whether changing its statement yields more passing trajectories from a
fixed number of teacher rollouts.

\subsection{Curating and Improving Trajectories}

Trajectory curation determines which agent behavior becomes training
data. Rejection-sampling fine-tuning keeps rollouts whose final patches
pass verification~\cite{pan2024swegym}, and further filters remove
invalid tool use, timeouts, or context overruns~\cite{sweworld2026} or
examine ineffective calls and inconsistent
state~\cite{contextasatool2026}. SWE-TRACE studies process supervision for
long trajectories~\cite{swetrace2026}, and SWE-Replay reuses trajectory
prefixes to reduce repeated work~\cite{swereplay2026}. P2T is closely
related, since it studies the effectiveness and length of training
trajectories~\cite{p2t2026}, but it supervises trajectories with
privileged information about the reference patch. In contrast,
\pipeline{} change the task statement before the teacher acts and
withhold the reference patch from the drafting models.
\section{Conclusion}
\label{sec:conclusion}

We compared repeated teacher rollouts on one problem statement with
rollouts distributed across redrafted statements of the same executable
tasks. In the evaluated setup, statement portfolios resolved
\yieldGainRel{} more instances, and the student trained on
redrafted-statement data reached \studentProPortfolio{} on \evalBenchA{},
compared with \studentProRepeatK{}. These results support using statement
portfolios when collecting training data from an existing task pool (i.e., environment and tests are available).
Finally, practitioners should check whether statements clearly describe the
required change and consider enriching and varying them, while making
sure that a redraft adds no requirement that the task context does not
support.


\balance
\bibliographystyle{IEEEtran}
\bibliography{refs}

\end{document}